\documentclass[11pt]{article}
\usepackage{listings}
\usepackage{xcolor}
\usepackage[preprint]{acl}
\usepackage{algorithm}
\usepackage{algpseudocode}
\usepackage{times}
\usepackage{latexsym}
\usepackage{booktabs}
\usepackage{amsmath}
\usepackage{enumitem}
\setlist[enumerate]{nosep}
\usepackage[T1]{fontenc}
\usepackage[utf8]{inputenc}
\usepackage{url}
\usepackage{microtype}

\usepackage{inconsolata}

\usepackage{graphicx}

\title{DASC-SQL: Difficulty-aware and Structure-controllable Approach for Efficient Text-to-SQL Data Synthesis}

\author{%
  \begin{tabular}[t]{@{}c@{\hspace{1em}}c@{\hspace{1em}}c@{}}
    Wenwen Gong & Hao Liu & Haotian Gu \\
    China Agricultural & China Agricultural & China Agricultural \\
    University & University & University \\
    \texttt{wenweng@cau.edu.cn} & \texttt{sy20253082109@cau.edu.cn} & \texttt{15034917860@cau.edu.cn} \\
  \end{tabular}
  \AND
  \begin{tabular}[t]{@{}c@{\hspace{1em}}c@{\hspace{1em}}c@{}}
    Ma Jiaying & Jingjun Wang & Hanqing Zhang \\
    China Agricultural & China Agricultural & China Agricultural \\
    University & University & University \\
    \texttt{majiaying@cau.edu.cn} & \texttt{wangjingjun@cau.edu.cn} & \texttt{zhanghanqing.fly@gmail.com} \\
  \end{tabular}
  \AND
  Wei Wang\textsuperscript{*} \\
  Nankai University \\
  \texttt{weiwangorg@163.com} \\
  {\normalfont\small \textsuperscript{*}Corresponding author.}
}

\begin{document}
\maketitle
\begin{abstract}

Text-to-SQL translates natural language questions into executable SQL queries, democratizing database access for non-technical users. To address the scarcity of high-quality training data, existing synthesis methods pursue massive scale, yet face sharply diminishing returns and lack principled mechanisms to control synthesis direction. We introduce \textbf{DASC-SQL} (\textbf{D}ifficulty-\textbf{A}ware and \textbf{S}tructure-\textbf{C}ontrollable Approach for Efficient Text-to-SQL Data Synthesis), a pipeline that reorients data synthesis from volume maximization to difficulty-gap filling. DASC-SQL is built around a deterministic, AST-based SQL complexity metric decomposing queries into eight
structural dimensions, with Head/Tail Breaks stratification and a closed-loop, component-gap-guided pipeline for multi-stage correctness verification and diversity preservation. The pipeline operates using only 3,169 synthetic examples and QLoRA on a single GPU. Under a controlled equal-data comparison across seven benchmarks, our method outperforms all baselines and matches or exceeds full-parameter fine-tuning approaches using orders of magnitude more data, establishing diagnostic precision as a cost-effective paradigm for Text-to-SQL data augmentation.

\end{abstract}

\section{Introduction}

Text-to-SQL automatically translates natural language questions into executable SQL queries, enabling non-technical users to query databases directly. This capability has become critical as data-driven decision-making proliferates across industries. LLMs have driven accuracy beyond 80\% on Spider~\cite{yu2018spider} and BIRD~\cite{li2023can}, yet open-source models remain bottlenecked by the scarcity of high-quality, structurally diverse training data---particularly for complex queries.

\begin{figure}[t]
  \includegraphics[width=\columnwidth]{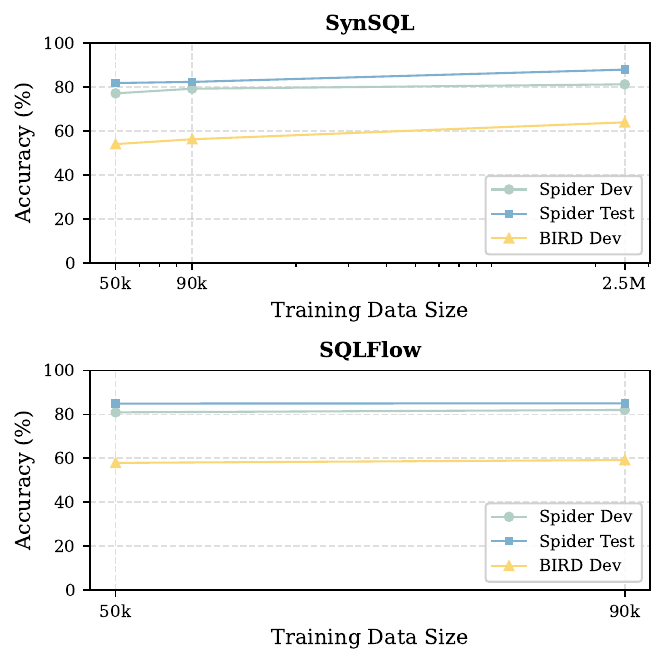}
  \caption{Execution accuracy of SynSQL and SQLFLOW at increasing synthetic data scales, both plateauing and favoring precision-driven over brute-force synthesis.}
  \label{fig:diminishing-returns}
\end{figure}

To address this bottleneck, data synthesis has become the dominant paradigm. Large-scale methods (OmniSQL~\cite{li2025omnisql}, 2.5M examples) and transformation-based methods (TEXT2SQL-FLOW~\cite{cai2025text2sql}, EVOLSQL~\cite{pan2026evolsql}) both synthesize data \emph{indiscriminately}, without a quantitative mechanism to determine \emph{which} queries are needed. Generation disproportionately reproduces simple patterns, while complex queries remain scarce. SAC-SQL~\cite{zhu2025learning} introduces structure-aware scoring with heuristically set weights, but its metric serves curriculum learning rather than guiding targeted generation. Moreover, both paradigms exhibit sharply diminishing returns: as Figure~\ref{fig:diminishing-returns} shows, a five-fold data increase yields only $\sim$2\% accuracy gain. The fundamental gap: \emph{existing methods can generate more data, but not the \textbf{right} data.}

Closing this gap is challenging for two reasons. First, SQL complexity has no agreed-upon quantitative definition---prior work treats difficulty as a qualitative label derived from benchmark annotations or few-shot exemplars, making it impossible to measure which regions of the complexity spectrum are under-represented, let alone to steer generation toward them. Second, targeted synthesis demands multi-dimensional quality control: generated queries must satisfy syntactic validity, executability, semantic faithfulness, structural diversity, and alignment with the specified difficulty target---all without human verification at scale.

We introduce \textbf{DASC-SQL} (\textbf{D}ifficulty-\textbf{A}ware and \textbf{S}tructure-\textbf{C}ontrollable approach for efficient Text-to-SQL data synthesis), which reorients synthesis from volume maximization to difficulty-gap filling. A deterministic, AST-based metric parses each query and counts occurrences across eight structural dimensions (JOINs, operators, grouping, subqueries, ordering, window functions, set operations, deduplication), yielding a component-level profile that reveals \emph{how} a query achieves its difficulty and makes distribution gaps precisely diagnosable. Based on this diagnosis, a closed-loop pipeline computes the deficit between current and target component proportions, steers generation toward the most under-represented constructs, and subjects each candidate to multi-stage verification: complexity compliance, cross-model reproducibility voting, SQL skeleton deduplication, and embedding-based diversity filtering. Accepted examples update component statistics, progressively closing distribution gaps across iterations. The pipeline operates with deliberate frugality, synthesizing only 3,169 examples (790$\times$ fewer than OmniSQL) and fine-tuning via QLoRA~\cite{dettmers2023qlora} on a single consumer GPU.

Our contributions are:

\begin{itemize}
\item A deterministic, AST-based SQL complexity metric decomposing queries into eight structural dimensions, enabling quantitative diagnosis of distribution gaps in Text-to-SQL training data.

\item A difficulty-gap-filling pipeline with closed-loop, component-gap-guided multi-stage correctness verification and diversity assurance.

\item Empirical demonstration that 3,169 targeted examples match or exceed large-scale undirected synthesis across seven benchmarks, establishing diagnostic precision as a cost-effective Text-to-SQL paradigm. Code is available at \url{https://anonymous.4open.science/r/DASC-SQL/}.
\end{itemize}

\section{Related Work}
\label{sec:related-work}

\subsection{Text-to-SQL Paradigms}

Text-to-SQL has progressed from early encoder-decoder~\cite{wang2020rat,cao2021lgesql,scholak2021picard} and T5-based constrained decoding~\cite{raffel2020exploring,Li2023GraphixT5MP} to contemporary LLM-driven approaches~\cite{deng2022recent,katsogiannis2023survey,qin2022survey}, catalyzed by cross-domain benchmarks, notably Spider~\cite{yu2018spider} and BIRD~\cite{li2023can}, which highlight persistent challenges for complex queries~\cite{Li2024TheDO}. Code LLMs~\cite{chen2021evaluating,roziere2023code,li2023starcoder} and parameter-efficient fine-tuning (LoRA~\cite{hu2022lora}, QLoRA~\cite{dettmers2023qlora}) have made open-source models competitive~\cite{gao2023text,hui2024qwen2}.

Recent work has increasingly adopted agent-based architectures that decompose SQL generation into specialized subtasks: DIN-SQL~\cite{pourreza2023din} pioneered decomposition-based prompting; MAC-SQL~\cite{wang2025mac} introduced multi-agent collaboration; DAIL-SQL~\cite{gao2023text} and ACT-SQL~\cite{Zhang2023ACTSQLIL} advanced in-context learning; CHASE-SQL~\cite{pourreza2025chase} achieved state-of-the-art results on BIRD through multi-path reasoning; despite these advances, open-source models remain bottlenecked by the scarcity of high-quality training data for complex queries.

\subsection{Data Augmentation for Text-to-SQL}

Data augmentation for Text-to-SQL spans large-scale synthesis from external databases~\cite{li2025omnisql,duan2025dsqg,caferouglu2025sing,yang2024synthesizing} and transformation-based perturbation of existing queries~\cite{cai2025text2sql,pan2026evolsql}. General LLM data synthesis shows small, curated datasets can match or exceed large-scale corpora~\cite{Zhou2023LIMALI,Gunasekar2023TextbooksAA}, motivating our approach. Despite their scale, current Text-to-SQL methods exhibit diminishing returns (OmniSQL's five-fold data increase yields only $\sim$2\% accuracy gain), and critically, none provides fine-grained, component-level control over the structural composition of generated queries. Generation remains undirected, disproportionately reproducing simple patterns while complex constructs remain persistently scarce. Robustness benchmarks~\cite{chang2023dr,gan2021exploring,gan2021towards} further reveal that models trained on uncontrolled synthetic data remain brittle under distribution shift, underscoring the need for structurally targeted augmentation.

\subsection{Quantifying SQL Complexity}

Prior work treats SQL difficulty qualitatively, through manual annotation~\cite{yu2018spider}, heuristic operator counts, or implicit few-shot exemplar selection~\cite{li2025omnisql,cai2025text2sql}. SAC-SQL~\cite{zhu2025learning} first proposed a quantitative structure-aware scoring function with component weights and interaction scores. However, SAC-SQL's metric serves \textbf{curriculum learning} (ordering existing examples) with heuristically set weights, and does not target controllable generation. We repurpose quantifiable complexity for \textbf{direction-controllable synthesis}: decomposing queries into eight independent, AST-based structural dimensions, identifying distributional gaps through principled stratification, and steering closed-loop generation toward the most under-represented structural deficits.

\section{Methodology}
\label{sec:methodology}

\begin{figure*}[ht]
  \centering
  \includegraphics[width=\textwidth]{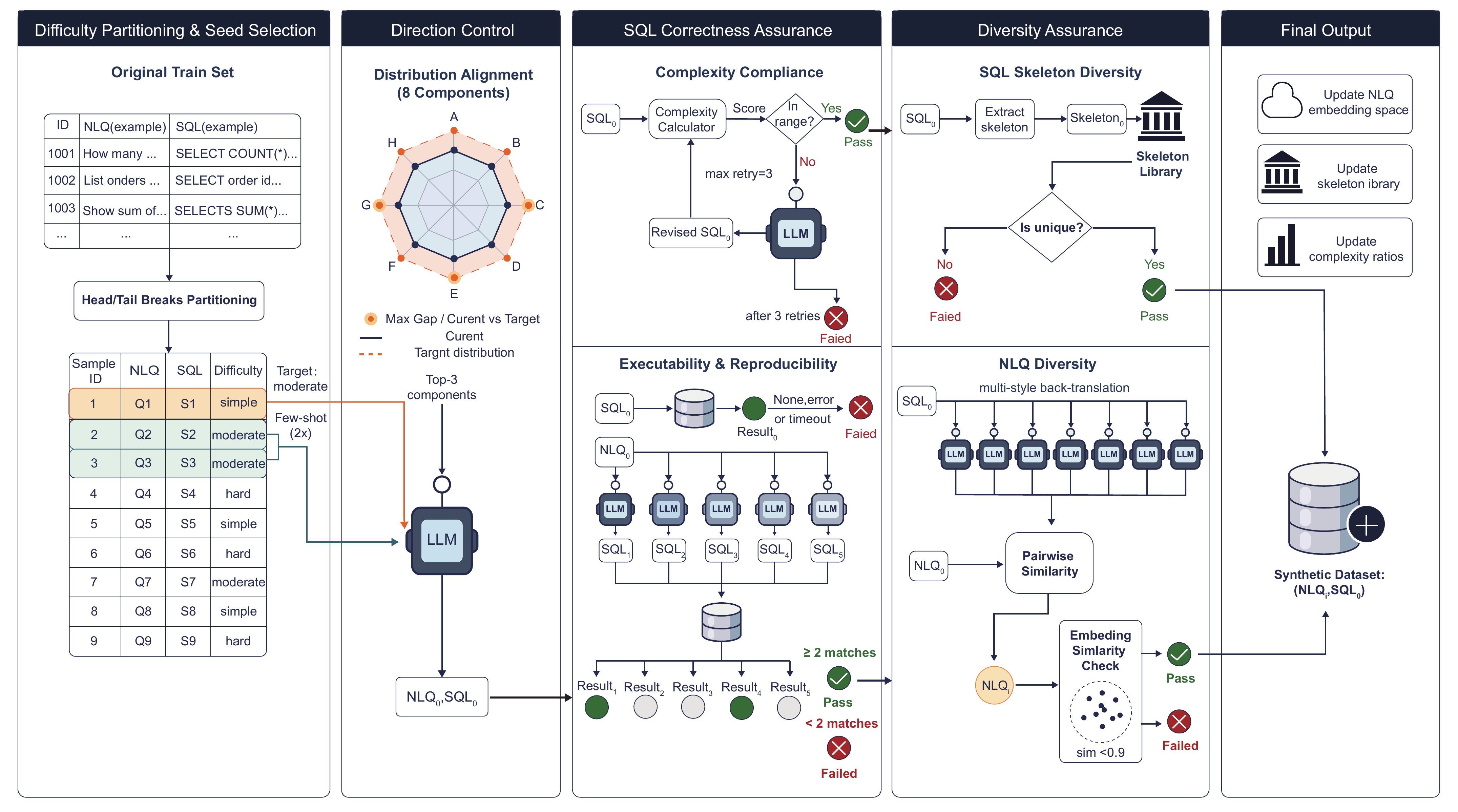}
  \caption{The DASC-SQL pipeline targeting a specific difficulty tier (moderate shown). Seed queries are parsed, scored, and stratified into simple, moderate, and hard tiers. Component-gap analysis steers the LLM to generate targeted candidates, which undergo complexity compliance, cross-model reproducibility verification, and diversity filtering. Accepted examples update the component ratios, skeleton library, and embedding index to close the feedback loop.}
  \label{fig:pipeline}
\end{figure*}

We propose \textbf{DASC-SQL}, a difficulty-guided data synthesis pipeline with five stages: difficulty partitioning and seed selection (Sec.~\ref{sec:partitioning}), direction control (Sec.~\ref{sec:direction-control}), correctness assurance (Sec.~\ref{sec:correctness}), diversity assurance (Sec.~\ref{sec:diversity}), and final output (Sec.~\ref{sec:final-output}). Figure~\ref{fig:pipeline} provides an overview.

\vspace{-6pt}

\subsection{Difficulty Partitioning \& Seed Selection}
\label{sec:partitioning}

\textbf{AST-based Complexity Metric.} We define a deterministic, quantitative complexity metric derived from query structure. We parse each SQL query into its Abstract Syntax Tree and count occurrences of eight structural construct categories, defining the complexity score \(\mathcal{S}\) as their weighted sum:

\begin{equation}
\label{eq:complexity}
\mathcal{S}(\text{SQL}) = \sum_{k=1}^{8} w_k \cdot c_k
\end{equation}

where \(c_k\) counts occurrences of construct \(k\): joins (\(c_1\)); logical, arithmetic, and advanced predicates (\(c_2\)); GROUP BY and HAVING (\(c_3\)); subqueries and CTEs (\(c_4\)); ORDER BY and LIMIT (\(c_5\)); window functions (\(c_6\)); set operations (\(c_7\)); and SELECT DISTINCT (\(c_8\)). Nested constructs are counted recursively through subqueries and CTEs. We adopt uniform weights \(w_k = 1\) for transparency; practitioners may adjust them for domain-specific preferences. This metric requires no training data, is fully traceable to specific AST nodes, and decomposes naturally into eight independent components, a property that directly enables the component-level gap analysis in Sec.~\ref{sec:direction-control}.

\textbf{Difficulty Stratification.} Applying \(\mathcal{S}\) reveals a long-tail distribution in both training sets. Head/Tail Breaks~\cite{jiang2013head}, designed for heavy-tailed data, identifies boundaries among simple, moderate, and hard tiers; IQR determines the hard-tier upper bound. Statistics are in Sec.~\ref{sec:setup}; rationale is in Appendix~\ref{sec:appendix-htb}.

\textbf{Seed Selection and Few-Shot Construction.} We designate moderate- and hard-tier queries as the eligible seed pool, excluding simple queries. The synthesis budget targets 50\% of the combined moderate and hard volume, allocated proportionally across BIRD and Spider (details in Sec.~\ref{sec:setup}). For each generation request, we retrieve 2--3 seed queries sharing at least one candidate component from gap analysis (Sec.~\ref{sec:direction-control}). Accepted moderate-tier queries may serve as few-shot exemplars for hard-tier synthesis.

\subsection{Direction Control}
\label{sec:direction-control}

The core premise of our pipeline is that synthesis should be steered toward under-represented structural components rather than applied uniformly. For each component \(k \in \mathcal{K}\), we compute the component proportion \(P_k\) as:

\begin{equation}
\label{eq:proportion}
P_k = \frac{\sum_{j=1}^{N} c_k^{(j)}}{\sum_{j=1}^{N} \mathcal{S}(\text{SQL}_j)}
\end{equation}

where \(N\) is the total number of queries in the current data pool (original + accepted synthetic). The component-gap vector is:

\begin{equation}
\label{eq:gap}
\Delta_k = P_k^{\text{target}} - P_k^{\text{current}}, \quad k \in \mathcal{K}
\end{equation}

At each iteration, we select the three components with the largest positive \(\Delta_k\) as the generation directive. The LLM receives a structured prompt specifying these target constructs and produces a candidate pair \((\text{NLQ}_0, \text{SQL}_0)\). As accepted candidates update \(P_k^{\text{current}}\), \(\Delta_k\) is recomputed, forming a closed loop that progressively closes distributional deficits. Practitioners can customize \(P_k^{\text{target}}\) for deployment-specific workloads.

\textbf{Prompt Design.} LLMs prompted loosely tend to default to simple patterns. We constrain generation through three mechanisms: (1) the prompt specifies the target difficulty tier and its numerical range; (2) the three components with largest \(\Delta_k\) are presented as candidate constructs, with the LLM self-assessing feasibility; (3) 2--3 seed queries sharing at least one target component serve as few-shot demonstrations, anchoring generation in the desired structural neighborhood.

Full prompt templates are in Appendix~\ref{sec:appendix-prompts}.
\subsection{SQL Correctness Assurance}
\label{sec:correctness}

Each candidate undergoes two-stage verification, with the first stage as a lightweight filter before the more computationally expensive second stage.

\textbf{Stage 1: Complexity Compliance.} We verify \(\text{SQL}_0\) falls within the target difficulty tier. Queries falling outside trigger a structured revision with the actual vs.\ required score and a directive to add or remove named constructs. Up to 3 attempts are allowed; non-conforming candidates are discarded.

\textbf{Stage 2: Executability \& Reproducibility.} \(\text{SQL}_0\) must execute against the target database and return a non-empty result set. For semantic verification, five independent LLMs with diverse architectures each receive \(\text{NLQ}_0\) and generate SQL independently. Let \(\mathcal{E}(\text{SQL}, \text{DB})\) denote the execution result set. A candidate passes if:
\begin{equation}
\label{eq:repro}
|\{m \in [1,5] \mid \mathcal{E}(\text{SQL}_m) = \mathcal{E}(\text{SQL}_0)\}| \ge 2
\end{equation}
i.e., at least two independently generated queries produce results identical to \(\text{SQL}_0\). Failed candidates are returned for revision, up to 3 attempts. This two-stage design filters out structurally invalid candidates before incurring the cost of multi-model execution. Correctness alone, however, is insufficient: verified candidates may still be structurally redundant, diluting the effective training signal.

\subsection{Diversity Assurance}
\label{sec:diversity}

We prevent redundancy at two complementary levels, syntactic and semantic, and actively enrich NLQ expressiveness, ensuring each accepted example contributes genuinely new information.

\textbf{SQL Skeleton Diversity.} Syntactic redundancy is the most direct form of waste: two queries differing only in table names, column names, or literal values teach the model nothing new about SQL structure. To detect such duplicates, we extract a structural \textit{skeleton} by normalizing all schema-specific identifiers into typed placeholders:
\begin{equation}
\label{eq:skeleton}
\text{skel}(\text{SQL}) = \text{replace}(\text{SQL},\; \text{id} \mapsto \texttt{[PH]})
\end{equation}
If \(\text{skel}(\text{SQL}_0)\) matches any entry in the skeleton library (covering all seed queries and previously accepted synthetic queries), the candidate is discarded as a syntactic duplicate.

\textbf{NLQ Diversity.} To enrich NLQ expressiveness and decouple from any single LLM's generation style, seven independent LLMs each back-translate \(\text{SQL}_0\) into a natural language question under a distinct stylistic instruction: formal, conversational, keyword-heavy, verbose, concise, domain-expert, and layperson. We then select the variant with the highest average cosine similarity to the other seven (plus the original \(\text{NLQ}_0\)), i.e., the most centrally representative formulation, as the final \(\text{NLQ}_0\). The final \(\text{NLQ}_0\) is embedded using a sentence transformer~\cite{reimers2019sentence}, and we compute its maximum cosine similarity against all previously accepted NLQs. Candidates exceeding threshold \(\tau = 0.9\) are discarded as near-duplicates, a conservative setting that allows legitimate paraphrases (e.g., ``show me'' vs.\ ``list'') while catching near-identical generations.

\subsection{Final Output}
\label{sec:final-output}

Once a candidate passes all verification and diversity checks, it is committed to the synthetic dataset. The NLQ embedding index, SQL skeleton library, and component proportion vector \(P_k^{\text{current}}\) are updated, ensuring the gap analysis in Eq.~\ref{eq:gap} operates on the current distribution and steering subsequent iterations toward remaining structural deficits. The updated seed pool also enables the cascading exemplar strategy (Sec.~\ref{sec:partitioning}).

\section{Experiment}
\label{sec:experiment}

\subsection{Experimental Setup}
\label{sec:setup}

We evaluate on seven benchmarks spanning in-domain, robustness, and out-of-domain scenarios (Table~\ref{tab:datasets}). Our synthetic data is derived exclusively from BIRD and Spider training sets; ScienceBenchmark serves purely as a held-out transfer test.
\begin{table}[ht]
\centering
\caption{Evaluation datasets.}
\label{tab:datasets}
\begin{tabular}{lcc}
\toprule
\textbf{Dataset} & \textbf{\# Examples} & \textbf{\# DBs} \\
\midrule
Spider (Dev) & 1,034 & 20 \\
Spider (Test) & 2,147 & 40 \\
BIRD & 1,534 & 76 \\
Spider-DK & 535 & 20 \\
Spider-Syn & 1,034 & 20 \\
Spider-Realistic & 508 & 20 \\
ScienceBenchmark & 299 & 3 \\
\bottomrule
\end{tabular}
\end{table}
\textbf{Baselines.} We compare against SQLFLOW~\cite{cai2025text2sql}, SynSQL-2.5M~\cite{li2025omnisql}, and Gretel~\cite{gretel-synthetic-text-to-sql-2024}. For SQLFLOW and Gretel, we randomly downsample 3,169 examples five times with different seeds and report the average accuracy. For SynSQL-2.5M, we downsample 3,169 examples proportionally to its internal difficulty label distribution. All baselines use identical QLoRA~\cite{dettmers2023qlora} settings, isolating synthesis quality as the sole variable.

\textbf{Evaluation Metrics.} We use Execution Accuracy (EX), which compares the execution results of the predicted and gold SQL queries against the target database. Unlike exact-set-match accuracy, EX does not penalize semantically equivalent but syntactically different queries, making it the standard metric in recent Text-to-SQL work.

\textbf{Implementation Details.} Synthesis uses Qwen3-Coder-480B; cross-model verification employs five LLMs (GLM-4.7, Kimi-K2.5, MiniMax-M2.5, Qwen3-Coder-Next, DeepSeek-V3.2). Fine-tuning uses QLoRA~\cite{dettmers2023qlora} (rank \(r=8\), \(\alpha=16\), 4-bit NF4) on a single RTX 5090, 3 epochs, batch size 2, gradient accumulation 8, learning rate \(5\times10^{-5}\) with cosine scheduling, and greedy decoding (temperature 0). Both Qwen2.5-Coder-7B-Instruct~\cite{hui2024qwen2} and Meta-Llama-3.1-8B-Instruct~\cite{grattafiori2024llama} are evaluated.

\textbf{Difficulty Partitioning and Synthesis Budget.} Tables~\ref{tab:stratification-bird} and~\ref{tab:stratification-spider} report the Head/Tail Breaks stratification results and per-dataset synthesis budget.

\begin{table}[ht]
\centering
\caption{Difficulty stratification and synthesis budget for BIRD.}
\label{tab:stratification-bird}
\begin{tabular}{lccc}
\toprule
\textbf{Tier} & \textbf{Range} & \textbf{\# Queries} & \textbf{\%} \\
\midrule
Simple     & [0,4]  & 5,718 & 61.7 \\
Moderate   & [5,7]  & 2,314 & 25.0 \\
Hard       & [8,14] & 1,234 & 13.3 \\
\midrule
\multicolumn{2}{l}{Non-simple total} & 3,548 \\
\multicolumn{2}{l}{Budget (mod. / hard)} & 1,156 / 618 \\
\bottomrule
\end{tabular}
\end{table}

\begin{table}[ht]
\centering
\caption{Difficulty stratification and synthesis budget for Spider.}
\label{tab:stratification-spider}
\begin{tabular}{lccc}
\toprule
\textbf{Tier} & \textbf{Range} & \textbf{\# Queries} & \textbf{\%} \\
\midrule
Simple     & [0,2]  & 4,173 & 59.9 \\
Moderate   & [3,4]  & 2,022 & 29.0 \\
Hard       & [5,7]  & 767  & 11.0 \\
\midrule
\multicolumn{2}{l}{Non-simple total} & 2,789 \\
\multicolumn{2}{l}{Budget (mod. / hard)} & 1,010 / 385 \\
\bottomrule
\end{tabular}
\end{table}

\subsection{Main Results}
\label{sec:results}
\begin{table*}[t]
\centering
\caption{Overall execution accuracy (\%) across all benchmarks. Qwen2.5-Coder-7B-Instruct (top) and Meta-Llama-3.1-8B-Instruct (bottom). Best per model group in \textbf{bold}.}
\label{tab:main-overall}
\resizebox{\textwidth}{!}{%
\begin{tabular}{l|ccccccc}
\toprule
\textbf{Model} & \textbf{BIRD Dev} & \textbf{Spider Dev} & \textbf{Spider Test} & \textbf{Spider-DK} & \textbf{Spider-Syn} & \textbf{Spider-Real.} & \textbf{ScienceBench.} \\
\midrule
\multicolumn{8}{c}{\textit{Qwen2.5-Coder-7B-Instruct}} \\
\midrule
SQLFLOW      & 53.8 & 81.3 & 81.7 & 65.6 & 66.7 & 68.1 & 39.4 \\
SynSQL       & 53.7 & 78.0 & 81.3 & 65.8 & 65.0 & 67.9 & 40.3 \\
Gretel       & 53.6 & 79.1 & 80.5 & 62.6 & 67.2 & 67.7 & 39.4 \\
Ours         & \textbf{54.1} & \textbf{81.9} & \textbf{84.3} & \textbf{71.8} & \textbf{67.7} & \textbf{69.9} & \textbf{42.1} \\
\midrule
\multicolumn{8}{c}{\textit{Meta-Llama-3.1-8B-Instruct}} \\
\midrule
SQLFLOW     & 47.3 & 79.7 & 77.6 & 63.0 & 64.4 & 70.5 & 43.4 \\
SynSQL            & 47.5 & 77.2 & 77.1 & 63.0 & 62.2 & 65.0 & 42.1 \\
Gretel            & 47.3 & 79.7 & 77.0 & 64.7 & \textbf{66.6} & \textbf{71.9} & 46.3 \\
Ours              & \textbf{48.8} & \textbf{80.9} & \textbf{79.3} & \textbf{66.5} & 65.3 & 69.9 & \textbf{48.8} \\
\bottomrule
\end{tabular}%
}
\end{table*}

\begin{table*}[t]
\centering
\caption{Execution accuracy (\%) by difficulty level. Qwen2.5-Coder-7B-Instruct (top) and Meta-Llama-3.1-8B-Instruct (bottom). Best per model group in \textbf{bold}.}
\label{tab:main-difficulty}
\resizebox{\textwidth}{!}{%
\begin{tabular}{l|ccc|cccc|cccc}
\toprule
& \multicolumn{3}{c|}{\textbf{BIRD Dev}} & \multicolumn{4}{c|}{\textbf{Spider Dev}} & \multicolumn{4}{c}{\textbf{Spider Test}} \\
\cmidrule(lr){2-4} \cmidrule(lr){5-8} \cmidrule(lr){9-12}
\textbf{Model} & Simple & Moderate & Chall. & Easy & Medium & Hard & Extra & Easy & Medium & Hard & Extra \\
\midrule
\multicolumn{12}{c}{\textit{Qwen2.5-Coder-7B-Instruct}} \\
\midrule
SQLFLOW      & \textbf{62.3} & 43.1 & 34.5 & 92.7 & 87.2 & \textbf{74.7} & 55.4 & 91.7 & 85.1 & 74.7 & 69.7 \\
SynSQL       & 61.5 & 43.8 & \textbf{35.9} & 89.9 & 84.8 & 67.8 & 53.0 & 90.2 & 84.9 & 74.1 & 70.0 \\
Gretel       & 61.0 & \textbf{45.0} & 33.8 & 93.1 & 86.8 & 69.5 & 47.6 & 90.9 & 84.1 & 73.9 & 66.9 \\
Ours         & 61.5 & \textbf{45.0} & \textbf{35.9} & \textbf{94.1} & \textbf{89.6} & 69.7 & \textbf{56.0} & \textbf{93.2} & \textbf{88.0} & \textbf{77.1} & \textbf{73.1} \\
\midrule
\multicolumn{12}{c}{\textit{Meta-Llama-3.1-8B-Instruct}} \\
\midrule
SQLFLOW     & 54.9 & 37.9 & 28.3 & 90.3 & 86.5 & \textbf{70.7} & 54.8 & 89.8 & 80.4 & 71.5 & 62.7 \\
SynSQL            & 54.5 & 38.6 & 31.0 & 91.1 & 82.7 & 62.6 & \textbf{56.6} & 89.1 & 80.9 & 68.9 & 63.0 \\
Gretel            & 54.3 & 37.7 & 33.1 & \textbf{91.9} & \textbf{88.8} & 69.5 & 54.8 & 89.6 & 80.2 & 68.9 & 63.3 \\
Ours              & \textbf{55.4} & \textbf{39.4} & \textbf{36.6} & 91.5 & 86.1 & \textbf{70.7} & 54.2 & \textbf{90.4} & \textbf{82.8} & \textbf{71.7} & \textbf{65.8} \\
\bottomrule
\end{tabular}%
}
\end{table*}
\vspace{-6pt}
Table~\ref{tab:main-overall} reports overall EX across all seven benchmarks under a controlled comparison: all methods use exactly 3,169 synthetic examples with identical QLoRA~\cite{dettmers2023qlora} settings, isolating synthesis quality as the sole variable. Notably, Gretel~\cite{gretel-synthetic-text-to-sql-2024} represents a commercial data synthesis platform, providing an industrial reference point alongside the two academic baselines. Our method achieves the highest score on every benchmark with Qwen2.5-Coder-7B-Instruct and on five of seven with Llama.

The overall gains are deliberately concentrated rather than uniform, which follows directly from our design. DASC-SQL excludes simple queries from its seed pool (Sec.~\ref{sec:partitioning}) and directs synthesis exclusively toward moderate and hard difficulty tiers. Since simple queries constitute approximately 60\% of each benchmark, their accuracy (near ceiling and nearly identical across methods) dominates the aggregate metric. Moreover, the 3,169 synthetic examples constitute only a small fraction of the full training corpus, which is dominated by the original BIRD and Spider training sets. The synthetic data serves as targeted difficulty reinforcement rather than replacing the base training distribution; substantial overall gains are therefore neither expected nor required for the method to be effective. The natural evaluation unit for a difficulty-gap-filling method is difficulty-stratified performance, where the synthetic data is designed to make a difference.

Table~\ref{tab:main-difficulty} provides this lens. Gains concentrate systematically on the hardest tiers across both models. On Qwen2.5-Coder-7B-Instruct, Spider Test Extra reaches 73.1\% ($+3.1$ over the best baseline) and Spider Test Hard reaches 77.1\% ($+2.4$); our method is best or tied-for-best on every difficulty level of Spider Test. On Llama, BIRD Challenging reaches 36.6\% ($+3.5$ over the best baseline) and Spider Test Extra reaches 65.8\% ($+2.5$). Simple-query accuracy remains fully competitive in all cases, confirming that targeted synthesis on hard queries strengthens model capability without degrading performance on simple patterns.

We further contextualize our results against \emph{full-parameter fine-tuning} outcomes reported in the original SynSQL and SQLFLOW papers. This comparison is deliberately asymmetric (full-parameter training on millions of examples versus QLoRA on 3,169) to stress-test whether diagnostic precision in data selection can offset radical reductions in both data volume and training capacity. OmniSQL-7B (full fine-tuning on 2.5M SynSQL plus CoT-enhanced Spider and BIRD) achieves 81.2\% on Spider Dev, 87.9\% on Spider Test, and 63.9\% on BIRD Dev~\cite{li2025omnisql}. Our Qwen-based model surpasses OmniSQL-7B on Spider Dev (81.9\% vs.\ 81.2\%) and is competitive on Spider Test (84.3\% vs.\ 87.9\%), while using QLoRA and less than 0.13\% of the training data. On BIRD Dev, the gap is larger (54.1\% vs.\ 63.9\%), reflecting the challenge of real-world query complexity under extreme data budgets. For SQLFLOW~\cite{cai2025text2sql}, our method surpasses its full-parameter fine-tuning results on multiple benchmarks: with Qwen, our Spider Dev (81.9\%) exceeds SQLFLOW (50K), and our Spider-DK (71.8\%) surpasses SQLFLOW (90K) combined with Spider and BIRD. With Llama, our Spider Dev (80.9\%) exceeds SQLFLOW (Spider+BIRD+90K) by over 6 points, and Spider Test (79.3\%) is also higher (data from TEXT2SQL-FLOW Table~2). On ScienceBenchmark, our method leads by $+5.4$ over SQLFLOW and $+6.7$ over SynSQL on Llama, indicating transfer of generalizable reasoning patterns. On robustness benchmarks, our method leads on Spider-DK (Qwen: $+6.0$ vs.\ SynSQL; Llama: $+1.8$ vs.\ Gretel) and on Spider-Syn with Qwen ($+0.5$ vs.\ Gretel).

\subsection{Ablation Study}
\label{sec:ablation}

We ablate each core component on Qwen2.5-Coder-7B-Instruct. ``w/o Direction Control'' removes the component-gap analysis (Sec.~\ref{sec:direction-control}): the LLM generates candidates without component-gap targets, though difficulty tier specification and few-shot exemplars are retained. ``w/o Correctness'' removes the entire SQL Correctness Assurance module (Sec.~\ref{sec:correctness}), including both complexity compliance checking and cross-model reproducibility verification. ``w/o Diversity'' removes the Diversity Assurance module (Sec.~\ref{sec:diversity}), including skeleton deduplication, multi-style back-translation, and NLQ similarity filtering. Table~\ref{tab:ablation-bird} and Table~\ref{tab:ablation-spider} report results on BIRD and Spider, respectively.

Removing \textbf{Diversity} causes the largest degradation on BIRD ($-0.8$), confirming that syntactic/semantic deduplication and multi-style back-translation prevent template overfitting on real-world schemas with rich structural variety. Removing \textbf{Correctness} reduces BIRD accuracy by 0.4 points, with its impact most pronounced on challenging queries where execution errors and semantic misalignment are hardest to detect. Removing \textbf{Direction Control} yields the smallest drop on BIRD ($-0.3$). On Spider, however, removing Direction Control drops Spider Test by 3.5 points (84.3 $\to$ 80.8), indicating that undirected generation particularly weakens cross-database generalization. This divergence between BIRD and Spider reflects their structural differences: BIRD's real-world schemas benefit most from diversity and correctness, while Spider's synthetic schemas are more sensitive to targeted construct coverage provided by direction control. Removing Correctness or Diversity also degrades both Dev and Test. All three components contribute meaningfully.

\begin{table}[ht]
\centering
\caption{Ablation study on BIRD Dev (Qwen2.5-Coder-7B-Instruct).}
\label{tab:ablation-bird}
\begin{tabular}{lc}
\toprule
\textbf{Configuration} & \textbf{BIRD Dev} \\
\midrule
w/o Direction Control & 53.8 \\
w/o Correctness       & 53.7 \\
w/o Diversity         & 53.3 \\
\midrule
Full Model (Ours)     & \textbf{54.1} \\
\bottomrule
\end{tabular}
\end{table}

\begin{table}[ht]
\centering
\caption{Ablation study on Spider (Qwen2.5-Coder-7B-Instruct).}
\label{tab:ablation-spider}
\begin{tabular}{lcc}
\toprule
\textbf{Configuration} & \textbf{Dev} & \textbf{Test} \\
\midrule
w/o Direction Control & 81.3 & 80.8 \\
w/o Correctness       & 79.9 & 81.0 \\
w/o Diversity         & 81.7 & 80.2 \\
\midrule
Full Model (Ours)     & \textbf{81.9} & \textbf{84.3} \\
\bottomrule
\end{tabular}
\end{table}

\subsection{Analysis}

\begin{figure}[ht]
  \centering
  \includegraphics[width=\columnwidth]{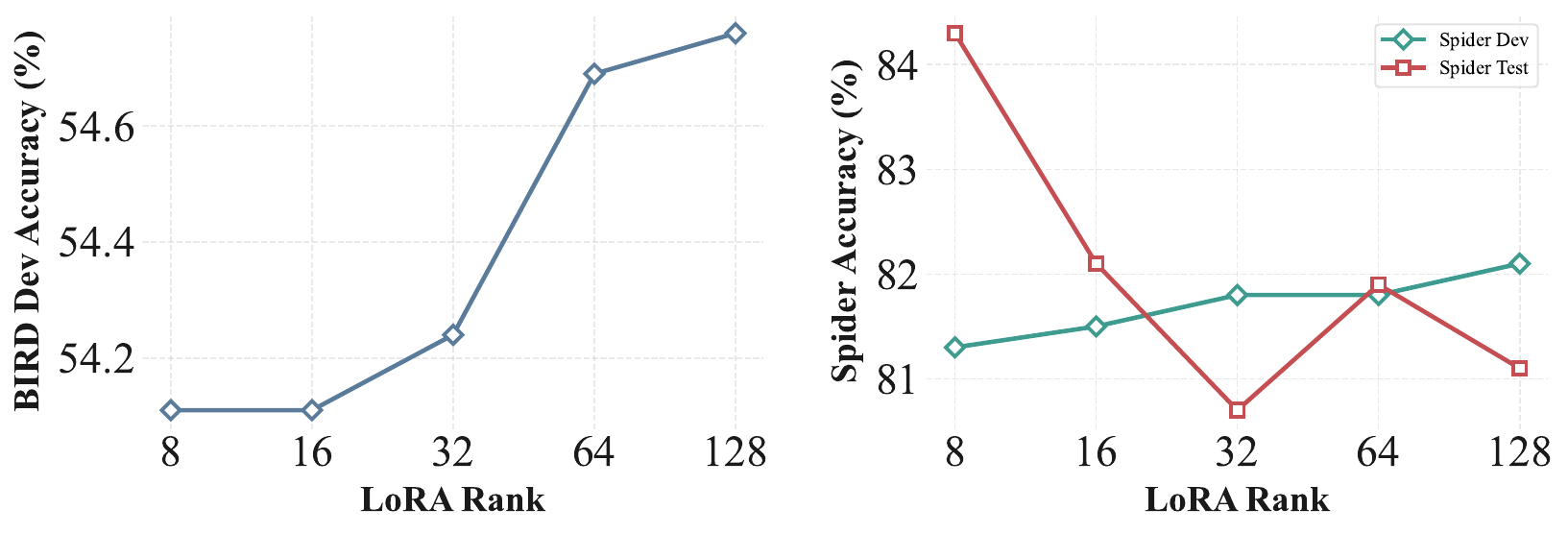}
  \caption{Effect of LoRA rank on execution accuracy (\%), Qwen2.5-Coder-7B-Instruct.}
  \label{fig:rank-accuracy}
\end{figure}

\textbf{Effect of LoRA Rank.} Figure~\ref{fig:rank-accuracy} reports accuracy across LoRA~\cite{hu2022lora} ranks \(r \in \{8, 16, 32, 64, 128\}\) on Qwen2.5-Coder-7B-Instruct, with BIRD Dev on the left and Spider Dev \& Test on the right.

BIRD Dev accuracy rises monotonically from 54.11\% at \(r=8\) to 54.76\% at \(r=128\) (\(+0.65\)), indicating that complex real-world queries benefit from higher-rank adapters, though the modest gain suggests the primary bottleneck is data coverage rather than adapter capacity.

Spider exhibits a notable Dev--Test divergence. Spider Dev improves from 81.3\% at \(r=8\) to 82.1\% at \(r=128\) (\(+0.8\)). Spider Test, however, peaks at 84.3\% at \(r=8\) then declines to 82.1\% at \(r=16\), recovering to 81.9\% at \(r=64\) before dropping to 81.1\% at \(r=128\). This non-monotonic pattern with an expanding Dev--Test gap at higher ranks is characteristic of overfitting: larger adapters memorize training-distribution idiosyncrasies. The strong Test performance at the minimal \(r=8\) setting confirms robust training signal under the most constrained parameter budget.

\textbf{Pipeline Yield.} Table~\ref{tab:pipeline-yield} reports the progression of LLM-generated candidates through each verification stage. BIRD exhibits a lower overall yield (39.1\%) than Spider (44.4\%), driven by higher execution failure (42.0\% vs.\ 41.0\%) and reproducibility failure (8.5\% vs.\ 3.3\%), as BIRD's complex real-world schemas are more prone to empty-result SQL and queries admitting multiple valid formulations. The complexity compliance rate remains stable across datasets (76.3--78.6\%), confirming that our prompt design generalizes across difficulty distributions. The Spider synthesis pipeline completes in approximately 28 hours on CPU and BIRD in 36 hours, with a total LLM API cost under USD 140 for the full 3,169-example dataset. Fine-tuning is performed on a single consumer GPU (RTX 5090) via QLoRA.

\begin{table}[ht]
\centering
\caption{Pipeline yield analysis across datasets.}
\label{tab:pipeline-yield}
\begin{tabular}{@{}lcc@{}}
\toprule
\textbf{Stage} & \textbf{Spider} & \textbf{BIRD} \\
\midrule
Candidates generated & 3,143 & 4,537 \\
Complexity Compliance & 78.6\% & 76.3\% \\
Executability & 59.0\% & 58.0\% \\
Reproducibility & 96.7\% & 91.5\% \\
Diversity & 99.0\% & 96.6\% \\
\midrule
Accepted & 1,395 & 1,774 \\
Overall yield (\%) & 44.4\% & 39.1\% \\
\bottomrule
\end{tabular}
\end{table}

\begin{figure}[h]
  \centering
  \includegraphics[width=\columnwidth]{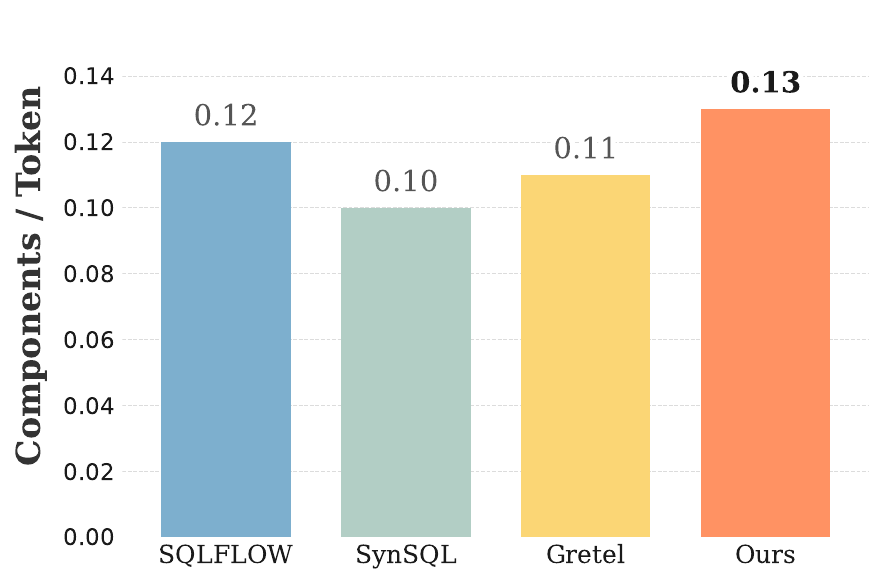}
  \caption{Structural density (components / token) across synthetic datasets, measured on each method's full
  synthetic data.}
  \label{fig:info-density}
\end{figure}

\textbf{Information Density.} Figure~\ref{fig:info-density} compares average tokens per query, average complexity score \(\mathcal{S}\), and structural density (components per token) across synthetic datasets. SynSQL produces the longest queries on average (104.4 tokens, \(\mathcal{S}=9.67\)), yet its density (0.10) is the lowest, indicating that additional length comes from verbose or redundant constructs rather than concentrated structural patterns. DASC-SQL achieves the highest density (0.13) with moderate query length (54.9 tokens) and complexity (\(\mathcal{S}=6.94\)). This high information density (more structural components per token) is associated with DASC-SQL's stronger performance at equal data scale: each example contributes more concentrated training signal than comparably sized subsets of SynSQL and SQLFLOW, confirming that direction-controlled generation produces structurally efficient queries rather than merely complex ones.
\vspace{-8pt}
\section{Conclusion}
\label{sec:conclusion}

We introduced \textbf{DASC-SQL}, a difficulty-guided data synthesis pipeline that reorients Text-to-SQL augmentation from volume maximization to targeted gap-filling. Built around an AST-based complexity metric and a closed-loop pipeline with multi-stage verification and diversity preservation, DASC-SQL generates only 3,169 examples yet achieves performance competitive with full-parameter fine-tuning methods using orders of magnitude more data, using QLoRA fine-tuning on a single consumer GPU. Gains systematically concentrate on complex queries across two model architectures and seven benchmarks.

Ablation confirms that each core component (direction control, correctness verification, and diversity assurance) contributes independently. These results demonstrate that identifying \emph{what} to synthesize matters more than \emph{how much} data to generate. This shift from data volume to data precision opens a cost-effective path for Text-to-SQL.

\section*{Limitations}
\label{sec:limitations}

This work is deliberately scoped to small-scale, data-efficient synthesis; whether our approach generalizes to larger budgets and full-parameter fine-tuning remains to be tested. Evaluation is confined to English cross-domain benchmarks, and synthesis is tied to the SQLite dialect. 
The AST-based metric captures only structural complexity---not schema-linking ambiguity, domain knowledge, or semantic ambiguity. The eight structural dimensions and uniform component weights are transparent defaults, though practitioners may require domain-specific weighting. The synthesis budget and target distribution are fixed heuristics whose optimality has not been empirically validated.


\newpage
\bibliography{custom}

\begin{thebibliography}{38}
\providecommand{\natexlab}[1]{#1}

\bibitem[{Cafero{\u{g}}lu et~al.(2025)Cafero{\u{g}}lu, {\c{C}}elik, and Ulusoy}]{caferouglu2025sing}
Hasan~Alp Cafero{\u{g}}lu, Mehmet~Serhat {\c{C}}elik, and {\"O}zg{\"u}r Ulusoy. 2025.
\newblock Sing-sql: A synthetic data generation framework for in-domain text-to-sql translation.
\newblock \emph{arXiv preprint arXiv:2509.25672}.

\bibitem[{Cai et~al.(2025)Cai, Liang, Xu, Xie, Zhang, and Cui}]{cai2025text2sql}
Qifeng Cai, Hao Liang, Chang Xu, Tao Xie, Wentao Zhang, and Bin Cui. 2025.
\newblock Text2sql-flow: A robust sql-aware data augmentation framework for text-to-sql.
\newblock \emph{arXiv preprint arXiv:2511.10192}.

\bibitem[{Cao et~al.(2021)Cao, Chen, Chen, Zhao, Zhu, and Yu}]{cao2021lgesql}
Ruisheng Cao, Lu~Chen, Zhi Chen, Yanbin Zhao, Su~Zhu, and Kai Yu. 2021.
\newblock Lgesql: Line graph enhanced text-to-sql model with mixed local and non-local relations.
\newblock In \emph{Proceedings of the 59th Annual Meeting of the Association for Computational Linguistics and the 11th International Joint Conference on Natural Language Processing (Volume 1: Long Papers)}, pages 2541--2555.

\bibitem[{Chang et~al.(2023)Chang, Wang, Dong, Pan, Zhu, Li, Lan, Zhang, Jiang, Lilien et~al.}]{chang2023dr}
Shuaichen Chang, Jun Wang, Mingwen Dong, Lin Pan, Henghui Zhu, Alexander~Hanbo Li, Wuwei Lan, Sheng Zhang, Jiarong Jiang, Joseph Lilien, and 1 others. 2023.
\newblock Dr. spider: A diagnostic evaluation benchmark towards text-to-sql robustness.
\newblock \emph{arXiv preprint arXiv:2301.08881}.

\bibitem[{Chen et~al.(2021)Chen, Tworek, Jun, Yuan, Pinto, Kaplan, Edwards, Burda, Joseph, Brockman et~al.}]{chen2021evaluating}
Mark Chen, Jerry Tworek, Heewoo Jun, Qiming Yuan, Henrique Ponde De~Oliveira Pinto, Jared Kaplan, Harri Edwards, Yuri Burda, Nicholas Joseph, Greg Brockman, and 1 others. 2021.
\newblock Evaluating large language models trained on code.
\newblock \emph{arXiv preprint arXiv:2107.03374}.

\bibitem[{Deng et~al.(2022)Deng, Chen, and Zhang}]{deng2022recent}
Naihao Deng, Yulong Chen, and Yue Zhang. 2022.
\newblock Recent advances in text-to-sql: A survey of what we have and what we expect.
\newblock In \emph{Proceedings of the 29th International conference on computational linguistics}, pages 2166--2187.

\bibitem[{Dettmers et~al.(2023)Dettmers, Pagnoni, Holtzman, and Zettlemoyer}]{dettmers2023qlora}
Tim Dettmers, Artidoro Pagnoni, Ari Holtzman, and Luke Zettlemoyer. 2023.
\newblock Qlora: Efficient finetuning of quantized llms.
\newblock \emph{Advances in neural information processing systems}, 36:10088--10115.

\bibitem[{Duan et~al.(2025)Duan, Wu, Liu, Zhang, Wang, Han, Yu, Yan, and Liang}]{duan2025dsqg}
Shaoming Duan, Youxuan Wu, Chuanyi Liu, Yuhao Zhang, Zirui Wang, Peiyi Han, Shengyuan Yu, Liang Yan, and Yingwei Liang. 2025.
\newblock Dsqg-syn: Synthesizing high-quality data for text-to-sql parsing by domain specific question generation.
\newblock In \emph{Findings of the Association for Computational Linguistics: NAACL 2025}, pages 2971--2989.

\bibitem[{Gan et~al.(2021{\natexlab{a}})Gan, Chen, Huang, Purver, Woodward, Xie, and Huang}]{gan2021towards}
Yujian Gan, Xinyun Chen, Qiuping Huang, Matthew Purver, John~R Woodward, Jinxia Xie, and Pengsheng Huang. 2021{\natexlab{a}}.
\newblock Towards robustness of text-to-sql models against synonym substitution.
\newblock In \emph{Proceedings of the 59th Annual Meeting of the Association for Computational Linguistics and the 11th International Joint Conference on Natural Language Processing (Volume 1: Long Papers)}, pages 2505--2515.

\bibitem[{Gan et~al.(2021{\natexlab{b}})Gan, Chen, and Purver}]{gan2021exploring}
Yujian Gan, Xinyun Chen, and Matthew Purver. 2021{\natexlab{b}}.
\newblock Exploring underexplored limitations of cross-domain text-to-sql generalization.
\newblock In \emph{Proceedings of the 2021 Conference on Empirical Methods in Natural Language Processing}, pages 8926--8931.

\bibitem[{Gao et~al.(2023)Gao, Wang, Li, Sun, Qian, Ding, and Zhou}]{gao2023text}
Dawei Gao, Haibin Wang, Yaliang Li, Xiuyu Sun, Yichen Qian, Bolin Ding, and Jingren Zhou. 2023.
\newblock Text-to-sql empowered by large language models: A benchmark evaluation.
\newblock \emph{arXiv preprint arXiv:2308.15363}.

\bibitem[{Grattafiori et~al.(2024)Grattafiori, Dubey, Jauhri, Pandey, Kadian, Al-Dahle, Letman, Mathur, Schelten, Vaughan et~al.}]{grattafiori2024llama}
Aaron Grattafiori, Abhimanyu Dubey, Abhinav Jauhri, Abhinav Pandey, Abhishek Kadian, Ahmad Al-Dahle, Aiesha Letman, Akhil Mathur, Alan Schelten, Alex Vaughan, and 1 others. 2024.
\newblock The llama 3 herd of models.
\newblock \emph{arXiv preprint arXiv:2407.21783}.

\bibitem[{Gunasekar et~al.(2023)Gunasekar, Zhang, Aneja, Mendes, Giorno, Gopi, Javaheripi, Kauffmann, de~Rosa, Saarikivi, Salim, Shah, Behl, Wang, Bubeck, Eldan, Kalai, Lee, and Li}]{Gunasekar2023TextbooksAA}
Suriya Gunasekar, Yi~Zhang, Jyoti Aneja, Caio C'esar~Teodoro Mendes, Allison~Del Giorno, Sivakanth Gopi, Mojan Javaheripi, Piero Kauffmann, Gustavo de~Rosa, Olli Saarikivi, Adil Salim, S.~Shah, Harkirat~Singh Behl, Xin Wang, S{\'e}bastien Bubeck, Ronen Eldan, Adam~Tauman Kalai, Yin~Tat Lee, and Yuan-Fang Li. 2023.
\newblock \href {https://api.semanticscholar.org/CorpusID:259203998} {Textbooks are all you need}.
\newblock \emph{ArXiv}, abs/2306.11644.

\bibitem[{Hu et~al.(2022)Hu, Shen, Wallis, Allen-Zhu, Li, Wang, Wang, Chen et~al.}]{hu2022lora}
Edward~J Hu, Yelong Shen, Phillip Wallis, Zeyuan Allen-Zhu, Yuanzhi Li, Shean Wang, Liang Wang, Weizhu Chen, and 1 others. 2022.
\newblock Lora: Low-rank adaptation of large language models.
\newblock \emph{Iclr}, 1(2):3.

\bibitem[{Hui et~al.(2024)Hui, Yang, Cui, Yang, Liu, Zhang, Liu, Zhang, Yu, Lu et~al.}]{hui2024qwen2}
Binyuan Hui, Jian Yang, Zeyu Cui, Jiaxi Yang, Dayiheng Liu, Lei Zhang, Tianyu Liu, Jiajun Zhang, Bowen Yu, Keming Lu, and 1 others. 2024.
\newblock Qwen2. 5-coder technical report.
\newblock \emph{arXiv preprint arXiv:2409.12186}.

\bibitem[{Jiang(2013)}]{jiang2013head}
Bin Jiang. 2013.
\newblock Head/tail breaks: A new classification scheme for data with a heavy-tailed distribution.
\newblock \emph{The Professional Geographer}, 65(3):482--494.

\bibitem[{Katsogiannis-Meimarakis and Koutrika(2023)}]{katsogiannis2023survey}
George Katsogiannis-Meimarakis and Georgia Koutrika. 2023.
\newblock A survey on deep learning approaches for text-to-sql.
\newblock \emph{The VLDB Journal}, 32(4):905--936.

\bibitem[{Li et~al.(2024)Li, Luo, Chai, Li, and Tang}]{Li2024TheDO}
Boyan Li, Yuyu Luo, Chengliang Chai, Guoliang Li, and Nan Tang. 2024.
\newblock \href {https://api.semanticscholar.org/CorpusID:270214429} {The dawn of natural language to sql: Are we fully ready? [experiment, analysis \& benchmark ]}.
\newblock \emph{Proc. VLDB Endow.}, 17:3318--3331.

\bibitem[{Li et~al.(2025)Li, Wu, Zhang, Huang, Zhang, Jiang, Wang, Zhang, Chen, Shi et~al.}]{li2025omnisql}
Haoyang Li, Shang Wu, Xiaokang Zhang, Xinmei Huang, Jing Zhang, Fuxin Jiang, Shuai Wang, Tieying Zhang, Jianjun Chen, Rui Shi, and 1 others. 2025.
\newblock Omnisql: Synthesizing high-quality text-to-sql data at scale.
\newblock \emph{arXiv preprint arXiv:2503.02240}.

\bibitem[{Li et~al.(2023{\natexlab{a}})Li, Hui, Cheng, Qin, Ma, Huo, Huang, Du, Si, and Li}]{Li2023GraphixT5MP}
Jinyang Li, Binyuan Hui, Reynold Cheng, Bowen Qin, Chenhao Ma, Nan Huo, Fei Huang, Wenyu Du, Luo Si, and Yongbin Li. 2023{\natexlab{a}}.
\newblock \href {https://api.semanticscholar.org/CorpusID:255998567} {Graphix-t5: Mixing pre-trained transformers with graph-aware layers for text-to-sql parsing}.
\newblock \emph{ArXiv}, abs/2301.07507.

\bibitem[{Li et~al.(2023{\natexlab{b}})Li, Hui, Qu, Yang, Li, Li, Wang, Qin, Geng, Huo et~al.}]{li2023can}
Jinyang Li, Binyuan Hui, Ge~Qu, Jiaxi Yang, Binhua Li, Bowen Li, Bailin Wang, Bowen Qin, Ruiying Geng, Nan Huo, and 1 others. 2023{\natexlab{b}}.
\newblock Can llm already serve as a database interface? a big bench for large-scale database grounded text-to-sqls.
\newblock \emph{Advances in Neural Information Processing Systems}, 36:42330--42357.

\bibitem[{Li et~al.(2023{\natexlab{c}})Li, Allal, Zi, Muennighoff, Kocetkov, Mou, Marone, Akiki, Li, Chim et~al.}]{li2023starcoder}
Raymond Li, Loubna~Ben Allal, Yangtian Zi, Niklas Muennighoff, Denis Kocetkov, Chenghao Mou, Marc Marone, Christopher Akiki, Jia Li, Jenny Chim, and 1 others. 2023{\natexlab{c}}.
\newblock Starcoder: may the source be with you!
\newblock \emph{arXiv preprint arXiv:2305.06161}.

\bibitem[{Meyer et~al.(2024)Meyer, Emadi, Nathawani, Ramaswamy, Boyd, Van~Segbroeck, Grossman, Mlocek, and Newberry}]{gretel-synthetic-text-to-sql-2024}
Yev Meyer, Marjan Emadi, Dhruv Nathawani, Lipika Ramaswamy, Kendrick Boyd, Maarten Van~Segbroeck, Matthew Grossman, Piotr Mlocek, and Drew Newberry. 2024.
\newblock \href {https://huggingface.co/datasets/gretelai/synthetic-text-to-sql} {{Synthetic-Text-To-SQL}: A synthetic dataset for training language models to generate sql queries from natural language prompts}.

\bibitem[{Pan et~al.(2026)Pan, Tao, Bai, Gao, Tao, Zhou, Cheung, and Ma}]{pan2026evolsql}
Xuanguang Pan, Chongyang Tao, Jiayuan Bai, Jianling Gao, Zhengwei Tao, Xiansheng Zhou, Gavin Cheung, and Shuai Ma. 2026.
\newblock Evolsql: Structure-aware evolution for scalable text-to-sql data synthesis.
\newblock \emph{arXiv preprint arXiv:2601.04875}.

\bibitem[{Pourreza et~al.(2025)Pourreza, Li, Sun, Chung, Talaei, Kakkar, Gan, Saberi, Ozcan, and Arik}]{pourreza2025chase}
Mohammadreza Pourreza, Hailong Li, Ruoxi Sun, Yeounoh Chung, Shayan Talaei, Gaurav~Tarlok Kakkar, Yu~Gan, Amin Saberi, Fatma Ozcan, and Sercan Arik. 2025.
\newblock Chase-sql: Multi-path reasoning and preference optimized candidate selection in text-to-sql.
\newblock In \emph{International Conference on Learning Representations}, volume 2025, pages 60385--60415.

\bibitem[{Pourreza and Rafiei(2023)}]{pourreza2023din}
Mohammadreza Pourreza and Davood Rafiei. 2023.
\newblock Din-sql: Decomposed in-context learning of text-to-sql with self-correction.
\newblock \emph{Advances in neural information processing systems}, 36:36339--36348.

\bibitem[{Qin et~al.(2022)Qin, Hui, Wang, Yang, Li, Li, Geng, Cao, Sun, Si et~al.}]{qin2022survey}
Bowen Qin, Binyuan Hui, Lihan Wang, Min Yang, Jinyang Li, Binhua Li, Ruiying Geng, Rongyu Cao, Jian Sun, Luo Si, and 1 others. 2022.
\newblock A survey on text-to-sql parsing: Concepts, methods, and future directions.
\newblock \emph{arXiv preprint arXiv:2208.13629}.

\bibitem[{Raffel et~al.(2020)Raffel, Shazeer, Roberts, Lee, Narang, Matena, Zhou, Li, and Liu}]{raffel2020exploring}
Colin Raffel, Noam Shazeer, Adam Roberts, Katherine Lee, Sharan Narang, Michael Matena, Yanqi Zhou, Wei Li, and Peter~J Liu. 2020.
\newblock Exploring the limits of transfer learning with a unified text-to-text transformer.
\newblock \emph{Journal of machine learning research}, 21(140):1--67.

\bibitem[{Reimers and Gurevych(2019)}]{reimers2019sentence}
Nils Reimers and Iryna Gurevych. 2019.
\newblock Sentence-bert: Sentence embeddings using siamese bert-networks.
\newblock In \emph{Proceedings of the 2019 conference on empirical methods in natural language processing and the 9th international joint conference on natural language processing (EMNLP-IJCNLP)}, pages 3982--3992.

\bibitem[{Roziere et~al.(2023)Roziere, Gehring, Gloeckle, Sootla, Gat, Tan, Adi, Liu, Sauvestre, Remez et~al.}]{roziere2023code}
Baptiste Roziere, Jonas Gehring, Fabian Gloeckle, Sten Sootla, Itai Gat, Xiaoqing~Ellen Tan, Yossi Adi, Jingyu Liu, Romain Sauvestre, Tal Remez, and 1 others. 2023.
\newblock Code llama: Open foundation models for code.
\newblock \emph{arXiv preprint arXiv:2308.12950}.

\bibitem[{Scholak et~al.(2021)Scholak, Schucher, and Bahdanau}]{scholak2021picard}
Torsten Scholak, Nathan Schucher, and Dzmitry Bahdanau. 2021.
\newblock Picard: Parsing incrementally for constrained auto-regressive decoding from language models.
\newblock In \emph{Proceedings of the 2021 conference on empirical methods in natural language processing}, pages 9895--9901.

\bibitem[{Wang et~al.(2020)Wang, Shin, Liu, Polozov, and Richardson}]{wang2020rat}
Bailin Wang, Richard Shin, Xiaodong Liu, Oleksandr Polozov, and Matthew Richardson. 2020.
\newblock Rat-sql: Relation-aware schema encoding and linking for text-to-sql parsers.
\newblock In \emph{Proceedings of the 58th annual meeting of the association for computational linguistics}, pages 7567--7578.

\bibitem[{Wang et~al.(2025)Wang, Ren, Yang, Liang, Bai, Chai, Yan, Zhang, Yin, Sun et~al.}]{wang2025mac}
Bing Wang, Changyu Ren, Jian Yang, Xinnian Liang, Jiaqi Bai, Linzheng Chai, Zhao Yan, Qian-Wen Zhang, Di~Yin, Xing Sun, and 1 others. 2025.
\newblock Mac-sql: A multi-agent collaborative framework for text-to-sql.
\newblock In \emph{Proceedings of the 31st International Conference on Computational Linguistics}, pages 540--557.

\bibitem[{Yang et~al.(2024)Yang, Hui, Yang, Yang, Lin, and Zhou}]{yang2024synthesizing}
Jiaxi Yang, Binyuan Hui, Min Yang, Jian Yang, Junyang Lin, and Chang Zhou. 2024.
\newblock Synthesizing text-to-sql data from weak and strong llms.
\newblock In \emph{Proceedings of the 62nd Annual Meeting of the Association for Computational Linguistics (Volume 1: Long Papers)}, pages 7864--7875.

\bibitem[{Yu et~al.(2018)Yu, Zhang, Yang, Yasunaga, Wang, Li, Ma, Li, Yao, Roman et~al.}]{yu2018spider}
Tao Yu, Rui Zhang, Kai Yang, Michihiro Yasunaga, Dongxu Wang, Zifan Li, James Ma, Irene Li, Qingning Yao, Shanelle Roman, and 1 others. 2018.
\newblock Spider: A large-scale human-labeled dataset for complex and cross-domain semantic parsing and text-to-sql task.
\newblock In \emph{Proceedings of the 2018 conference on empirical methods in natural language processing}, pages 3911--3921.

\bibitem[{Zhang et~al.(2023)Zhang, Cao, Chen, Xu, and Yu}]{Zhang2023ACTSQLIL}
Hanchong Zhang, Ruisheng Cao, Lu~Chen, Hongshen Xu, and Kai Yu. 2023.
\newblock \href {https://api.semanticscholar.org/CorpusID:264491000} {Act-sql: In-context learning for text-to-sql with automatically-generated chain-of-thought}.
\newblock In \emph{Conference on Empirical Methods in Natural Language Processing}.

\bibitem[{Zhou et~al.(2023)Zhou, Liu, Xu, Iyer, Sun, Mao, Ma, Efrat, Yu, Yu, Zhang, Ghosh, Lewis, Zettlemoyer, and Levy}]{Zhou2023LIMALI}
Chunting Zhou, Pengfei Liu, Puxin Xu, Srini Iyer, Jiao Sun, Yuning Mao, Xuezhe Ma, Avia Efrat, Ping Yu, L.~Yu, Susan Zhang, Gargi Ghosh, Mike Lewis, Luke Zettlemoyer, and Omer Levy. 2023.
\newblock \href {https://api.semanticscholar.org/CorpusID:258822910} {Lima: Less is more for alignment}.
\newblock \emph{ArXiv}, abs/2305.11206.

\bibitem[{Zhu et~al.(2025)Zhu, Li, Cui, and Du}]{zhu2025learning}
Xiaohu Zhu, Qian Li, Lizhen Cui, and Yuntao Du. 2025.
\newblock Learning sql like a human: Structure-aware curriculum learning for text-to-sql generation.
\newblock In \emph{Findings of the Association for Computational Linguistics: EMNLP 2025}, pages 3545--3559.

\end{thebibliography}
\clearpage
\appendix
\section{Why Head/Tail Breaks for SQL Complexity Score Stratification}
\label{sec:appendix-htb}

\begin{figure}[ht]
  \centering
  \includegraphics[width=\columnwidth]{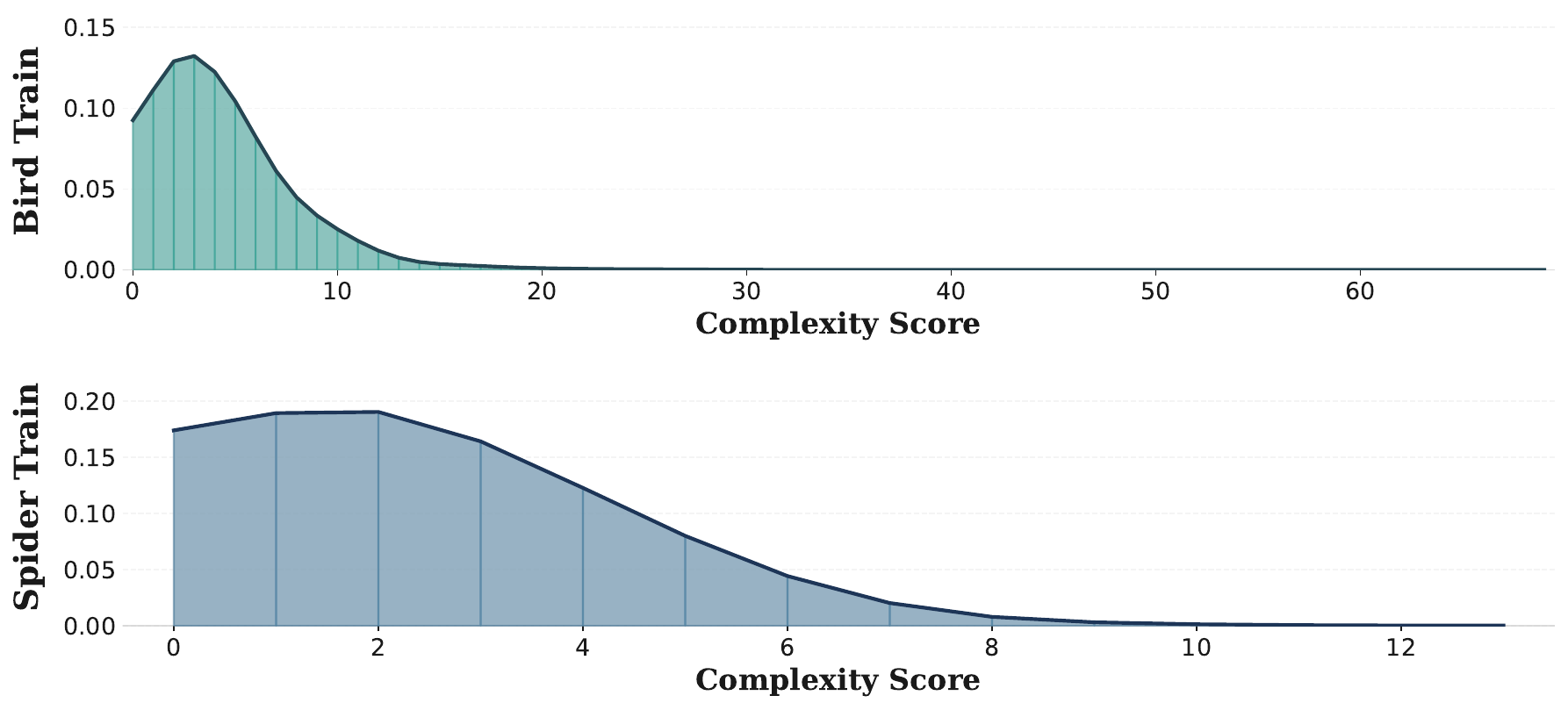}
  \caption{Distribution of \(\mathcal{S}\) across BIRD and Spider training sets, illustrating the heavy-tailed pattern that motivates Head/Tail Breaks stratification.}
  \label{fig:heavy-tail}
\end{figure}

Our complexity metric \(\mathcal{S}\) maps each SQL query to a \textbf{single scalar value} (Eq.~\ref{eq:complexity}), making query difficulty inherently one-dimensional. Figure~\ref{fig:heavy-tail} illustrates the empirical distribution of \(\mathcal{S}\) across the BIRD and Spider training sets, confirming a pronounced heavy-tail pattern: the vast majority of queries cluster at low scores, while a small fraction extend into a long, sparse tail of high-complexity constructs. This one-dimensional, heavy-tailed structure fundamentally constrains the choice of stratification method.

\textbf{Why not clustering?} SQL complexity scores are \textbf{ordinal}: a query scoring 12 is structurally more complex than one scoring 6, but asserting it is ``twice as complex'' carries no semantic meaning. The difference between scores 2 and 4 is not equivalent to that between 10 and 12 in any interpretable sense. Standard clustering algorithms are fundamentally mismatched to this data type:

\begin{itemize}
    \item \textbf{K-means} assumes continuous, interval-scale variables and minimizes Euclidean distances to cluster centroids. For ordinal complexity scores, Euclidean distance has no geometric interpretation---the ``distance'' between scores 1 and 3 is not comparable to that between 8 and 10. Moreover, K-means presupposes spherical, equal-variance clusters, an assumption violated by the heavy-tailed, monotonically decaying distribution of SQL complexity.

    \item \textbf{Gaussian Mixture Models (GMM)} impose a parametric form---each cluster is assumed to follow a Gaussian distribution. The one-dimensional complexity distribution is highly skewed with a long right tail, bearing no resemblance to a mixture of symmetric Gaussians. Fitting GMM components to such data produces spurious clusters driven by distributional mismatch rather than meaningful structural boundaries.

    \item \textbf{DBSCAN} relies on local density estimation via a distance threshold \(\epsilon\). In heavy-tailed data, the head (dense region of simple queries) and the tail (sparse region of complex queries) exhibit radically different densities. No single \(\epsilon\) can simultaneously capture the dense low-complexity clusters and the sparse high-complexity outliers. DBSCAN either merges distinct difficulty regimes in the head or discards genuine hard queries as noise.
\end{itemize}

\textbf{Why mathematical stratification?} With one-dimensional ordinal data, the problem reduces to finding meaningful \textit{cut points} along the score axis. This is intrinsically a classification-boundary problem, not a geometric clustering problem. Head/Tail Breaks~\cite{jiang2013head} is purpose-built for this scenario: it operates solely on the arithmetic mean and the rank-order of values, recursively partitioning the data at the mean until the tail no longer exhibits a heavy-tailed structure. It requires no assumptions about inter-value spacing, cluster shape, variance homogeneity, or the number of clusters---properties that make it uniquely suited to stratifying one-dimensional, heavy-tailed ordinal data. We complement it with IQR to define the upper bound of the hard tier, preventing extreme outliers from dominating the synthesis budget.

\section{Prompt Templates}
\label{sec:appendix-prompts}

We provide the full prompt templates used in the synthesis pipeline. The complexity rules template (Listing~\ref{lst:complexity}) translates the eight-component AST metric into a human-readable rubric supplied at inference time. The synthesis prompt (Listing~\ref{lst:synthesis}) directs the LLM to produce exactly one candidate NLQ--SQL pair meeting the target complexity range, with component emphasis guidance and underused-table exploration to promote structural diversity. The retry prompt (Listing~\ref{lst:retry}) provides structured diagnostic feedback---actual vs.\ target score and a per-component breakdown---enabling the LLM to correct out-of-range generations.

\begin{lstlisting}[
  caption={Complexity rules template.},
  label={lst:complexity},
  language={},
  basicstyle=\ttfamily\scriptsize,
  columns=fullflexible,
]
### Complexity Scoring (AST-based, each occurrence = +1)
| Component    | What counts                    |
|--------------|--------------------------------|
| A_JOIN       | Each JOIN clause               |
| B_Function   | COUNT, AVG, SUBSTR, CAST...    |
| B_Logic      | Each AND, OR, NOT              |
| B_Arithmetic | Each +, -, *, /, %             |
| B_CASE       | Each CASE expression           |
| B_Predicate  | IN, BETWEEN, LIKE, EXISTS, IS  |
| C_GROUP      | GROUP BY present -> +1         |
| C_HAVING     | HAVING present -> +1           |
| D_Subquery   | Each subquery/CTE (recurse)    |
| E_ORDER      | ORDER BY present -> +1         |
| E_LIMIT      | LIMIT present -> +1            |
| F_Window     | Each OVER() window clause      |
| G_SetOp      | UNION / INTERSECT / EXCEPT     |
| H_DISTINCT   | Each SELECT DISTINCT           |

TARGET: total complexity score {lo}--{hi}.
\end{lstlisting}

\begin{lstlisting}[
  caption={Synthesis prompt template.},
  label={lst:synthesis},
  language={},
  basicstyle=\ttfamily\scriptsize,
  columns=fullflexible,
]
You are a Senior SQLite query architect.
Generate EXACTLY one SQL query with complexity {lo}--{hi}.

{complexity_rules}

### Database Schema
{schema_str}

### Component Emphasis
The following components are selected for emphasis.
STEP 1: Evaluate whether each component below is
  naturally applicable to this database schema.
STEP 2: For each FEASIBLE component, incorporate it.
  Skip any unnatural or meaningless ones.

{comp_guide}

### Schema Exploration
Underused tables: {underused_tables}
Focus on columns, relationships, and data that
reference examples below did NOT touch.

### Reference Examples
{few_shot}

### Output Format (strictly follow)
[QUESTION-START] question [QUESTION-END]
[SQL-START] SQL [SQL-END]
\end{lstlisting}

\begin{lstlisting}[
  caption={Retry prompt template.},
  label={lst:retry},
  language={},
  basicstyle=\ttfamily\scriptsize,
  columns=fullflexible,
]
### RETRY --- Attempt {attempt}/{max_attempts}
Previous score = {prev_score} (target: {lo}--{hi})
Breakdown: {breakdown}
Diagnosis: {diagnosis}

{complexity_rules}

### Database Schema
{schema_str}

### Component Emphasis
{comp_guide}

### Schema Exploration
  Underused tables: {underused_tables}

Adjust SQL to land in [{lo}, {hi}]. Output:
[QUESTION-START] question [QUESTION-END]
[SQL-START] SQL [SQL-END]
\end{lstlisting}

\section{DASC-SQL Synthesis Algorithm}
\label{sec:appendix-algorithm}

Algorithm~\ref{alg:dascsql} summarizes the closed-loop synthesis pipeline described in Sec.~\ref{sec:methodology}. The loop structure highlights how each accepted example updates the component proportion vector \(P_k^{\text{current}}\), steering subsequent iterations toward remaining structural deficits.

\begin{algorithm}[h]
\caption{DASC-SQL Synthesis Pipeline}
\label{alg:dascsql}
\begin{algorithmic}[1]
\State \textbf{Input:} Seed queries \(\mathcal{Q}_{\text{seed}}\) (BIRD + Spider train), synthesis budget \(B\)
\State \textbf{Output:} Synthetic dataset \(\mathcal{D}_{\text{syn}}\)
\Statex
\State Parse all \(q \in \mathcal{Q}_{\text{seed}}\) into ASTs, compute \(\mathcal{S}(q)\) via Eq.~(\ref{eq:complexity})
\State Apply Head/Tail Breaks to \(\{\mathcal{S}(q)\}\) \(\to\) simple / moderate / hard tiers
\State \(\mathcal{Q}_{\text{pool}} \gets \{q \mid q \in \text{moderate} \cup \text{hard}\}\)
\State Initialize \(\mathcal{D}_{\text{syn}} \gets \emptyset\), skeleton library \(\mathcal{L} \gets \emptyset\), embedding index \(\mathcal{E} \gets \emptyset\)
\State Compute \(P_k^{\text{current}}\) for all \(k \in \{1,\dots,8\}\) via Eq.~(\ref{eq:proportion}); set uniform \(P_k^{\text{target}}\)
\While{\(|\mathcal{D}_{\text{syn}}| < B\)}
    \State \(\Delta_k \gets P_k^{\text{target}} - P_k^{\text{current}}\) for all \(k\) \quad \Comment{Component gap vector}
    \State Select top-3 components with largest \(\Delta_k\); select target difficulty tier
    \State Retrieve 2--3 few-shot exemplars from \(\mathcal{Q}_{\text{pool}}\) sharing \(\ge 1\) target component
    \State Generate \((\text{NLQ}_0, \text{SQL}_0) \gets \text{LLM}(\text{prompt}, \text{schema}, \text{components}, \text{exemplars})\)
    \For{attempt = 1 to 3}
        \If{\(\mathcal{S}(\text{SQL}_0)\) not in target tier range}
            \State Revise via retry prompt; \textbf{continue}
        \EndIf
        \If{\(\text{SQL}_0\) fails execution or returns empty result}
            \State Revise; \textbf{continue}
        \EndIf
        \State Generate \(\text{SQL}_1,\dots,\text{SQL}_5\) from 5 independent LLMs given \(\text{NLQ}_0\)
        \If{\(|\{m \mid \mathcal{E}(\text{SQL}_m) = \mathcal{E}(\text{SQL}_0)\}| < 2\)}
            \State Revise; \textbf{continue}
        \EndIf
        \State \textbf{break} \Comment{Verification passed}
    \EndFor
    \If{all 3 attempts exhausted} \State \textbf{discard}; \textbf{continue} \EndIf
    \If{\(\text{skel}(\text{SQL}_0) \in \mathcal{L}\) or \(\max\text{cosine}(\text{NLQ}_0, \mathcal{E}) > \tau\)}
        \State \textbf{discard}; \textbf{continue} \Comment{Diversity check}
    \EndIf
    \State \(\text{NLQ} \gets\) most central variant from multi-style back-translation
    \State \(\mathcal{D}_{\text{syn}} \gets \mathcal{D}_{\text{syn}} \cup \{(\text{NLQ}, \text{SQL}_0)\}\)
    \State Update \(\mathcal{L}\), \(\mathcal{E}\), \(P_k^{\text{current}}\), \(\mathcal{Q}_{\text{pool}}\) \quad \Comment{Closed-loop feedback}
\EndWhile
\State \Return \(\mathcal{D}_{\text{syn}}\)
\end{algorithmic}
\end{algorithm}

\end{document}